\documentclass[aps,prl,reprint]{revtex4-1}

\usepackage{graphicx}
\usepackage{dcolumn}
\usepackage{bm}

\usepackage{subfigure}
\usepackage{amsmath}
\usepackage{soul,color,xcolor}
\definecolor{myColor}{rgb}{0.8039,0,0}
\begin{document}

\preprint{APS/123-QED}

\title{Energy- and momentum-resolved single-shot yield fluctuations in BSV-driven atomic strong-field ionization}

\author{Haodong Liu$^{1}$}
\author{Xiaoxiao Long$^{1}$}
\author{Peizeng Li$^{1}$}
\author{Yunquan Liu$^{1,2,3}$}%
\email{Yunquan.liu@pku.edu.cn}

\affiliation{
$^1$State Key Laboratory for Mesoscopic Physics and Frontiers Science Center for Nano-Optoelectronics,\\
School of Physics, Peking University, Beijing 100871, China\\
\mbox{$^2$Collaborative Innovation Center of Extreme Optics, Shanxi University, Taiyuan, Shanxi 030006, China\\}
\mbox{$^3$Peking University Yangtze Delta Institute of Optoelectronics, Nantong, Jiangsu 226010, China}\\
}

\date{\today}

\begin{abstract}
Strong-field ionization provides a fundamental route for probing nonlinear electron dynamics on ultrafast time scales, but it has been explored almost exclusively with classical coherent driving fields. Intense quantum light sources, particularly bright squeezed vacuum (BSV), now make it possible to ask how macroscopic photon-number fluctuations affect nonperturbative electron emission. Here we address this question by performing shot-resolved BSV–photoelectron coincidence measurements in strong-field ionization of xenon atoms, with simultaneous access to the single-shot driving intensity and the energy- and momentum-resolved photoelectron response. By calibrating the intensity-dependent ionization probability with a pulse-integrated ADK response, we reconstruct the single-pulse ionization-yield distribution and quantify its fluctuations in electron momentum space. We find that intensity-conditioned BSV-driven spectra recover coherent-field-like cutoff scaling, while the reconstructed yield fluctuations increase toward higher electron energies and momenta, showing that high-energy electrons preferentially sample rare high-intensity BSV shots. Beyond ensemble-averaged spectra or photoelectron-number statistics, this approach resolves the momentum- and energy-dependent transfer of quantum-light fluctuations into atomic ionization yields. These results establish yield fluctuations as observables for strong-field quantum optics and benchmarks for theories beyond the classical-field approximation.

\end{abstract}

\maketitle

Strong-field ionization is one of the central processes in ultrafast and strong-field physics, describing the removal of an electron from an atom or molecule by an intense electromagnetic field \cite{1965-keldysh-ionizationfieldstrong,2007-corkum-attosecondscience,2009-krausz-attosecondphysics}. When the electric field strength approaches the Coulomb field of atoms, the interaction becomes highly nonlinear and cannot be treated within the framework of perturbation theory \cite{1966PPT1,1967PPT2,1967PPT3}. Depending on the laser intensity and frequency, ionization may proceed through multiphoton absorption, tunneling ionization, or over-the-barrier ionization. These regimes form the foundation of attosecond science and strong-field physics, enabling the investigation of electron dynamics on their natural timescales \cite{2008Klingreview, 2018attosecondphotoelectron,2019HanattoclockPhysRevLett.123.073201,2021Hanphas-ofphaseattoclock,2024JPBEckart_2024,2025fang-UltrafastPhysicsStructured-2025a}. In most of studies, the driving field is almost universally treated as a classical coherent-state wave, in which photon statistics follows Poissonian distributions and the intensity fluctuations are relatively ignorable. This semiclassical picture has enabled a unified understanding of above-threshold ionization \cite{1979-agostini-freefreetransitionsfollowing}, high-harmonic generation \cite{1987McPherson:87,1988-ferray-multipleharmonicconversion1064}, and photoelectron imaging \cite{2004-itatani-tomographicimagingmolecular,2011-huismans-timeresolvedholographyphotoelectrons}, etc. 

Recently, the exploration of strong-field ionization with bright squeezed vacuum (BSV) \cite{2012-sh.iskhakov-superbunchedbrightsqueezed,2014-perez-brightsqueezedvacuumsource,2015-sharapova-schmidtmodesangular,2020-sharapova-propertiesbrightsqueezed,2026-Lyu-generationofsiglemode} is emerging as a new frontier in strong-field quantum optics \cite{2024-cruz-rodriguez-quantumphenomenaattosecond,2025-stammer-colloquiumquantumopticsa,2025-ciappina-highharmonicgenerationmeetsa}. Compared with coherent state light, BSV exhibits strongly super-Poissonian statistics characterized by giant photon-number fluctuations and strong intensity correlations. The emergence of intense nonclassical light sources makes it possible to explore a more fundamental question: how does the quantum state of a macroscopic driving field affect the nonperturbative electron dynamics? Theory predicts that high-harmonic generation and strong-field ionization driven by quantum light depends on the photon statistics of the driving field \cite{2023-gorlach-highharmonicgenerationdriven,2023-fang-strongfieldionizationhydrogen,2023laiPhysRevA.108.063101,2023PhysRevA.108.033110,2025-lyu-effectphotonquantum,2024-stammer-absencequantumoptical,2025riveradeanmicroscopicanalysisabovethresholdionization,2025milosvic,2025-li-quantumopticalsignaturessolidstate,2026-li-controltunnelingionization}, and that photon-number fluctuations can modify ultrafast electron trajectories through an effective photon-statistics force \cite{2023-eventzur-photonstatisticsforceultrafast}. Recent experiments have studied nonperturbative high-harmonic generation in solids driven by BSV \cite{2024-rasputnyi-highharmonicgenerationbright,2025-lemieux-photonbunchinghighharmonic,2025-tzur-attosecondresolvedquantumfluctuations,lyu2026attosecond}, photoelectron energy spectrum and photoelectron number distribution of strong-field ionization of metal nanotips driven by BSV \cite{2024-heimerl-multiphotonelectronemission,2025-heimerl-quantumlightdrives}. Photoelectron number distribution in the strong-field ionization of sodium atom was also recently measured \cite{2026jiangquantumboostednonlineartunnelingdriven}. In atomic gases, BSV-driven strong-field ionization of xenon atoms has recently been demonstrated, revealing fluctuation-enhanced holographic structures and suggesting a coherence-filtering mechanism for selected electron trajectories \cite{liu2026strong}. 

However, a complementary and more fundamental question remains open: how are the shot-to-shot photon-number fluctuations of BSV mapped into the ionization yield distribution and the energy- and momentum-resolved photoelectron response of the isolated atoms? The ensemble-averaged photoelectron-number spectra alone cannot answer this question \cite{2025-heimerl-quantumlightdrives}, because they mix many field realizations drawn from the broad BSV photon-number distribution. The fluctuations of BSV to high intensity will lead to plasma and space charge effect. For strong-field ionization of atoms, the mean photoelectron number will also depend on the gas density beside the parameters of the BSV pulse. For a nonlinear process such as strong-field ionization, the electron yield and high-energy part of the spectrum are expected to be disproportionately weighted by rare high-intensity shots. It is therefore essential to measure the BSV photon number distribution and photoelectron emission in coincidence and quantify the resulting yield fluctuations in energy and momentum space, which can help identify the sing-shot strong-field BSV response from the ensemble average. In this case, the photoelectron ionization rate should be controlled to be much less than the laser repetition rate. 

In this Letter, we report the measurement on energy- and momentum-resolved single-shot photoelectron yield statistics in strong-field ionization of xenon with BSV by the photon number and photoelectron coincidence measurements. By recording the single-shot BSV intensity and the corresponding photoelectron signal, we calibrate the photon-number-dependent ionization response and reconstruct the distribution of pulse-integrated electron yields. We show that intensity-conditioned photoelectron spectra recover the expected strong-field energy scaling, with the cutoff energy increasing approximately linearly with BSV intensity. To quantify the statistical imprint of the driving field, we evaluate the normalized second moment of the reconstructed electron yield in momentum and energy space. This quantity measures phase-space-resolved yield fluctuations rather than a directly measured electron number distribution. Its increase with photoelectron energy reveals that high-energy electrons are preferentially generated by the high-intensity tail of the BSV distribution, demonstrating the statistics transfer from quantum-light photon-number fluctuations to atomic continuum-electron observables.

\begin{figure}[htpb]
    \centering
    \includegraphics[width=8.6cm]{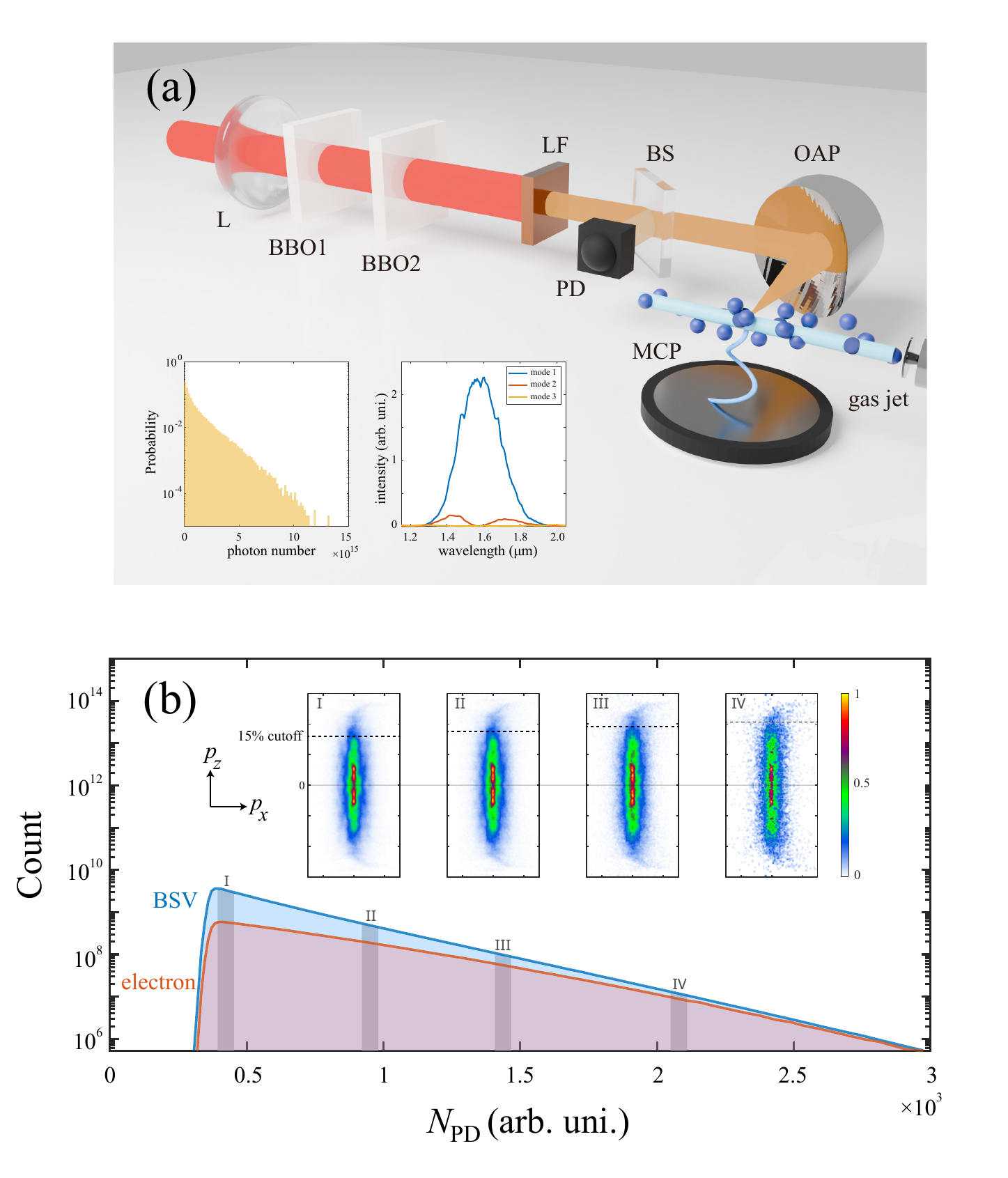}
    \caption{ Experimental scheme for intensity-conditioned BSV-driven atomic strong-field ionization. (a) Experimental setup. Laser pulses with a duration of $25\,\mathrm{fs}$ and a central wavelength of $800\,\mathrm{nm}$ are focused into two BBO crystals, BBO1 and BBO2, to generate bright squeezed vacuum centered at $1600\,\mathrm{nm}$ via spontaneous parametric down-conversion. A long-pass filter, LF, removes the residual pump. A photodiode, PD, records the single-shot BSV intensity, while an off-axis parabolic mirror, OAP, focuses the BSV field onto a rare-gas jet. Photoelectrons produced by strong-field ionization are detected by multi-channel plate (MCP) detector. The insets show the photon-number distribution and frequency-mode decomposition of the BSV; mode 2 and 3 are multiplied by 10 for clarity. (b) Shot-resolved BSV–photoelectron coincidence statistics. The blue curve shows the distribution of single-shot BSV intensities recorded by the PD, and the orange curve shows the corresponding detected electron counts binned by BSV intensity. The upper insets show photoelectron momentum distributions for four intensity-conditioned subsets (I, II, III, IV), corresponding from left to right to the gray shaded regions. Black dashed lines indicate the $15\%$ cutoff positions along the $p_z$ direction.}
    \label{fig. 1}
\end{figure}

Photoelectron number distribution can reveal the photoelectron statistics of atomic ionization to BSV \cite{2025-heimerl-quantumlightdrives}. However, achieving a reasonable number of photoelectron per shot depends on the experimental condition \cite{2025-lyu-effectphotonquantum}, including the gas density, BSV focusing geometry and pulse duration, together with the detector noise and efficiency. More fundamentally, probing the statistical yield response of single-shot BSV requires energy- and momentum-resolved measurements associated with the fluctuation of driving field on shot-by-shot basis rather than only measure ensemble-averaged photoelectron number. To that, the ionization rate should be much lower than the laser repetition to avoid false electron signal. 

We therefore combine single-shot BSV intensity detection with photoelectron momentum/energy measurement in coincidence, as sketched in Fig. \ref{fig. 1}(a).  {The linearly polarized near single-mode BSV pulses at the wavelength of $1600\,\mathrm{nm}$ are generated by frequency-degenerate type-I spontaneous parametric down-conversion, from femtosecond laser at $800\,\mathrm{nm}$ with a repetition rate of $3\,\mathrm{kHz}$, in a pair of 2-mm-thick BBO crystals placed symmetrically about the focus of an $f=1000 \,\mathrm{mm}$ lens. The average pulse energy of the generated BSV is ~$2\,\mu\mathrm{J}$.} The BSV has been characterized using a high sensitive spectrometer. The photon-number distribution and spectral mode decomposition are shown in the insets of Fig. \ref{fig. 1}(a). Accordingly, the BSV exhibit a second order correlation function of $g^{(2)}={<N(N-1)>}/{<N>^2}=2.596$. 

The BSV pulses were focused with {a silver-coated concave mirror ($f=75\,\mathrm{mm}$)} onto a supersonic xenon atomic gas jet {with a back pressure of 2 bar} via the cold-target recoil-ion reaction momentum spectroscopy (COLTRIMS)\cite{2000-dorner-coldtargetrecoil,2003-ullrich-recoilionelectronmomentum}. A homogeneous static electric field ($\sim4.6\,\mathrm{V/cm}$) and a magnetic field ($\sim6.5\,\mathrm{G}$) were employed to accelerate and guide the ionized ions and electrons to the microchannel plate detectors of COLTRIMS. {Before focusing into COLTRIMS, 1\% of BSV intensity were split and sampled by a photodiode. The output signal of photodiode were recorded by a high-speed data acquisition card.} This arrangement allows to assign each photoelectron to the same BSV intensity event, and the photoelectron is measured in coincidence with single charged ions.

The experiment is operated in a low-count regime, in which the electron ionization rate (less than $300\,\mathrm{electrons/s}$) is kept less than laser repetition rate ($3\,\mathrm{kHz}$) to avoid multi-hit ambiguity. Consequently, our measurement provides the BSV intensity-conditioned shot-by-shot photoelectron yield statistics rather than the photoelectron-number distributions. In Fig. \ref{fig. 1}(b), we show the photon statistics in coincidence with photoelectrons obtained in the experiment. The photons statistics exhibits the broad shot-to-shot intensity distribution of BSV (blue curve). Here, we note that the photodiode signal is related with the shot-to-shot intensity and the number of photons in a BSV pulse, which need the calibration. When measuring the BSV intensity in coincidence of photoelectrons, we can obtain the electron counts binned by the photodiode signal (red curve). Compared with the BSV intensity distribution, it reveals the nonlinear ionization response. Beside the photoelectron counts, we can also measure the photoelectron momentum distribution with respect to the shot-to-shot BSV intensity. As seen inset of Fig. \ref{fig. 1}(b), one can observe the extension of the electron momentum cutoff along the polarization direction as the BSV pulse intensity increases. Thus, the raw photon-photoelectron coincidence measurement directly indicates that the intensity conditioning is essential for resolving the strong-field response driven by BSV.

\begin{figure}[htpb]
    \centering
    \includegraphics[width=8.6cm]{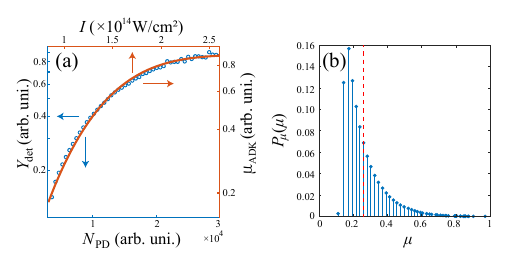}
    \caption{Reconstruction of the BSV-induced atomic ionization-yield distribution. (a) Calibration of the atomic ionization response. The blue circles show the experimentally measured electron yield as a function of the single-shot PD signal $N_{\mathrm{PD}}$, corresponding to the left and bottom axes. The orange curve shows the pulse-integrated ADK calculation as a function of the absolute peak intensity $I$, corresponding to the right and top axes. The fit provides the conversion between $N_{\mathrm{PD}}$, light intensity, and ionization yield. (b) Reconstructed distribution of the single-pulse ionization yield statistics for BSV-driven atomic strong-field ionization. The red dashed line indicates the mean yield $\bar{\mu}$. }
    \label{fig. 2}
\end{figure}


To quantify the intensity-dependent ionization response, we calibrate the single-shot PD signal $N_{\mathrm{PD}}$ against the absolute peak intensity $I$ and ionization yield $\mu$. {The PD samples a strongly attenuated branch of the BSV beam; consequently, its weakest signals overlap with the electronic baseline, and the lowest resolved PD bin does not represent zero optical intensity. Over the experimentally resolved range, we therefore use the affine calibration \(I(N_{\mathrm{PD}})=\alpha(N_{\mathrm{PD}}-N_0)\), where \(N_0\) denotes the effective zero-intensity intercept of the fitted calibration rather than the independently measured PD dark signal. The parameters \(\alpha\) and \(N_0\) are obtained by fitting the measured electron detection probability \(Y_{\mathrm{det}}(N_{\mathrm{PD}})\) with a pulse-integrated Ammosov-Delone-Krainov (ADK) probability \cite{1965-keldysh-ionizationfieldstrong,1986-ADK-1986JETP...64.1191A}.} For a given instantaneous laser intensity $I_0$, the ADK ionization rate $W_\mathrm{ADK}(I_0)=A_{lm}(\frac{2\kappa^3}{\sqrt{I_0}})^{2n^*-|m|-1}\exp(-\frac{2\kappa^3}{3\sqrt{I_0}})$ determines the ionization rate , where $\kappa=\sqrt{2I_p}$, $n^*=Z/\kappa$, $I_p=12.13\,\mathrm{eV}$ is the ionization potential for Xe, and $A_{lm}$ denotes the standard ADK prefactor for the $5p$ ionizing orbital. The single-pulse ionization yield is given by,
\begin{equation}
    \mu(I)=1-\exp\left[-\int dt \,W_{\mathrm{ADK}}\left(I f(t)\right)\right],
\end{equation}
in which $f(t)=\exp [-4\ln2 (\frac t\tau)^2]$ is the temporal envelope and $\tau=31.3\,\mathrm{fs}$ is the measured pulse duration (full width at half maximum) \cite{liu2026strong}. The measured response is fitted as $Y_{\mathrm{det}}(N_{\mathrm{PD}})=\eta\mu(\alpha\tilde{N}_{\mathrm{PD}})$, where $\eta$  is fitted to be $0.874$. This procedure gives the mapping $N_{\mathrm{PD}}\rightarrow I\rightarrow\mu$, and thus $\mu(I)$ is obtained from $Y_{det}(N_{\mathrm{PD}})$.

In Fig. \ref{fig. 2}(a), we show the nonlinear photoelectron yield $Y_\mathrm{det}$ with respect to $N_{\mathrm{PD}}$ (blue curve). Using the ADK theory, we can calibrate the corresponding intensity $I$ with respect to the single-pulse ionization yield $\mu$ (brown curve). The nonlinear increase of the electron signal with $N_{\mathrm{PD}}$ reflects strong-field nature of the ionization process with BSV. This mapping enables the measured BSV intensity distribution to be transferred into a reconstructed single-pulse ionization-yield distribution. Here $\mu$ denotes the expected single-pulse ionization-yield associated with a given measured BSV intensity, not an integer number of electrons. {For the calibrated peak-intensities range, the lowest resolved intensity bin corresponds to \(I_{\mathrm{min}}=1.07\times10^{14}\,\mathrm{W/cm^2}\), while the highest corresponds to \(I_{\mathrm{max}}=2.48\times10^{14}\,\mathrm{W/cm^2}\). Accordingly, for Xe at \(1600\,\mathrm{nm}\) the Keldysh parameter is \(\gamma=\sqrt{I_p/(2U_p)}\simeq0.3\)--\(0.5<1\). Thus, although the BSV distribution also contains low-intensity shots, the detected photoelectrons are predominantly generated in the tunneling-dominated nonperturbative regime.} Since $N_{\mathrm{PD}}$ is measured shot by shot and the response $\mu(N_{\mathrm{PD}})$ is monotonic, the probability conservation gives
\begin{equation}
P_\mu(\mu)=P_{\mathrm{PD}}[N_{\mathrm{PD}}(\mu)]\left|\frac{dN_{\mathrm{PD}}}{d\mu}\right|.
\end{equation}
This reconstruction assigns each BSV shot to the ionization-yield determined by the calibrated atomic response, and therefore isolates the intensity-induced component of the yield fluctuation. The dominant experimental uncertainty arises from the finite precision of the PD signal, which enters the calibration and reconstruction process. In  Fig. \ref{fig. 2}(b), we show the reconstructed single-pulse yield statistics $P_\mu(\mu)$. Most BSV shots correspond to small ionization yields, whereas rare high-intensity shots generate yields well above the mean $\bar{\mu}$. This indicates the nonlinear statistical transduction of BSV intensity fluctuations into atomic ionization-yield fluctuations.

This reconstruction follows the similar principle as the photoelectron-number distribution discussed in BSV-driven multiphoton emission from metal tips, but with a different response function and a different measured variable. In the electron-counting experiment for ionization of metal tips with BSV, $N_e$ is found to be $\propto N_{\mathrm{ph}}^n$, in which a Gamma-distributed BSV photon number is assumed to be transformed into a generalized $n$-th Gamma distribution of the photoelectron number for the $n$-photon ionization\cite{2024-heimerl-multiphotonelectronemission}. In the present gas-phase strong-field experiment, we instead use the expected photo-ionization yield in a single pulse, which is not necessarily an integer, and the calibrated ADK rate responses with $\mu(I)$ as the nonlinear mapping. Therefore $P_\mu(\mu)$ is not assumed to follow an generalized Gamma form. It is a directly reconstructed single-shot yield statistics of atomic photoionization by BSV light.

\begin{figure}[htpb]
    \centering
    \includegraphics[width=8.6cm]{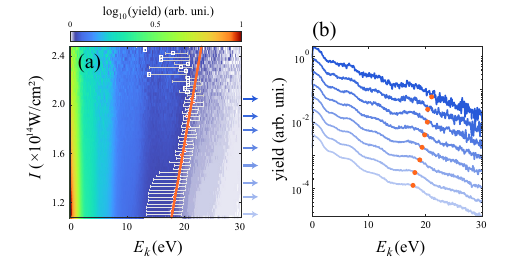}
    \caption{ Intensity-conditioned photoelectron spectra under BSV driving. (a) Photoelectron kinetic-energy spectra sorted by the single-shot BSV intensity. {The orange circles and white squares indicate the cutoff energies extracted using the \(3\%\) criterion, and the error bars span the cutoff energies obtained using the \(4\%\) and \(2\%\) criteria. The solid line is a linear fit cutoff, shown as orange circles. For the low-count intensity region, the cutoffs are shown as white squares, which are excluded from the fit because of their limited counting statistics. Arrows indicate the intensity bins corresponding to the representative spectra shown in (b).} (b) Representative spectra selected from (a), vertically offset by a factor of $10^{0.4}$ for clarity. Orange dots mark the same cutoff positions as in (a). The cutoff energy increases approximately linearly with BSV pulse intensity, consistent with the strong-field scaling expected for coherent-light-driven ionization.  }
    \label{fig. 3}
\end{figure}

Benefited from the shot-resolved measurement, we can further measure the photoelectron energy with respect to the intensity of each pulse of BSV, as shown in Fig. \ref{fig. 3}(a). With increasing intensity, the spectra extend to higher energy, indicating that the high-energy part of the BSV-driven electron spectrum originates predominantly from high-intensity shots. In single-shot measurements, photoelectrons driven by BSV exhibit the characteristic high-energy plateau and cut-off found in classical strong-field ionization. However, because each "shot" of squeezed light essentially acts as a different coherent state with a random amplitude and phase, these plateaus only become visible when post-selecting with specific photon numbers. 

We quantify this extension by defining the cutoff energy as the point where each conditioned spectrum decreases to $3\%$ of its maximum. The extracted cutoff, marked with red line and dots in Figs. \ref{fig. 3}(a,b), increases approximately linearly with the BSV intensity. This scaling is the same qualitative behavior expected for coherent-light-driven strong-field ionization, where the characteristic electron energy is governed by the ponderomotive energy $U_p\propto I$.

The agreement of the conditioned BSV spectra with coherent-field-like cutoff scaling shows that the instantaneous intensity remains the relevant control parameter for the atomic strong-field response. The difference introduced by BSV is statistical: the ensemble samples a broad distribution of intensities rather than a nearly fixed pulse energy. Consequently, the unconditioned BSV spectrum is a mixture over many conherent-state responses, whereas the intensity conditioning recovers the underlying intensity-dependent electron dynamics. Here, we note that, similar with strong-field ionization of metal tips {\cite{2025-heimerl-quantumlightdrives}}, we do not observe clear interference structure in the photoelectron energy spectrum.

Having established the intensity-dependent cutoff scaling, we next examine how the BSV-induced yield fluctuations are distributed in electron phase space. We use $Y_{det}$ for the directly measured electron detection probability, $\mu$ for the reconstructed pulse-integrated yield, and $\mu(\xi;N_{\mathrm{PD}})$ for the reconstructed yield in an energy or momentum bin $\xi$. The normalized second moment is given by,
\begin{equation}
\mathcal{M}_2(\xi)=\frac{<\mu(\xi;N_{\mathrm{PD}})^2>}{<\mu(\xi;N_{\mathrm{PD}})>^2}
\end{equation}
which quantifies the relative fluctuation of the reconstructed yield over the measured BSV intensity distribution. Since the electron detection rate is kept below unity, $\mathcal{M}_2$ is the normalized yield-fluctuation observable. 

\begin{figure}[htpb]
    \centering
    \includegraphics[width=8.6cm]{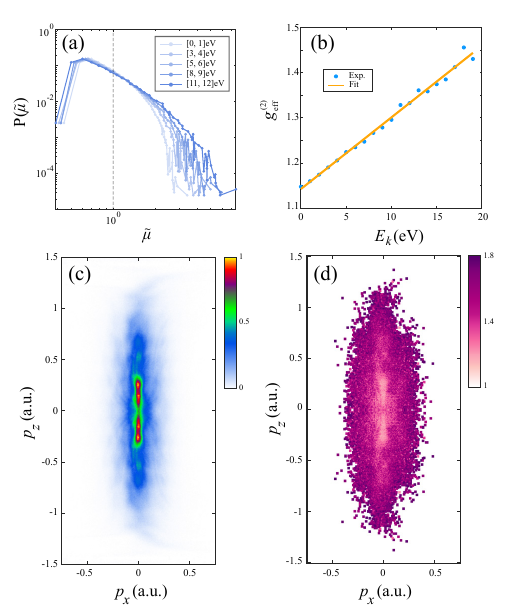}
    \caption{ Energy- and momentum-resolved fluctuations of the reconstructed photoelectron yield. (a) Energy-resolved distributions of the reconstructed electron yield. For each energy bin, the yield distribution is normalized by its mean value. (b) Energy dependence of the normalized yield fluctuation. The blue dots denote the experimental data, and the yellow line shows a linear fit. (c) Momentum-resolved photoelectron yield distribution for BSV-driven atomic strong-field ionization without intensity conditioning. (d) Momentum-resolved normalized yield fluctuation of the reconstructed electron yield. The increase of yield fluctuation with electron energy and momentum indicates that higher-energy electrons are more strongly weighted by the high-intensity tail of the BSV photon-number distribution. }
    \label{fig. 4}
\end{figure}

Figures \ref{fig. 4}(a) and \ref{fig. 4}(b) illustrate the energy-resolved yield fluctuation. The reconstructed energy-resolved yield distributions in Fig. \ref{fig. 4}(a) (normalized by their mean values) are broaden with increasing electron energy. Correspondingly, the energy-resolved fluctuation of $\mathcal{M}_2(E)$ ranges in $[1.15,1.45]$, which increases approximately linearly with energy, as shown in Fig. \ref{fig. 4}(b). The energy-resolved photoelectrons statistics reveals clear signature of super-bunching effect\cite{2024-heimerl-multiphotonelectronemission,2025-lyu-effectphotonquantum}. This behavior also reveals the similar physics as the cutoff scaling in Fig. \ref{fig. 3}: higher-energy electrons require higher instantaneous intensities and therefore sample the rare high-intensity tail of the BSV distribution more selectively. Low-energy electrons are produced over a broader range of intensities and exhibit weaker normalized fluctuations. 

In Figs. \ref{fig. 4}(c) and \ref{fig. 4}(d), we show the corresponding momentum-resolved fluctuation. Compared with the ensemble-averaged momentum distribution in Fig. \ref{fig. 4}(c), the normalized second moment $\mathcal{M}_2(\mathbf{p})$ in Fig. \ref{fig. 4}(d) increases toward larger final momenta. This momentum dependence is consistent with the energy-resolved trend and reflects the same intensity-selective mechanism. High-momentum electron channels are populated mainly by stronger BSV shots, while low-momentum channels average over a larger fraction of the BSV ensemble. 

The combined energy- and momentum-resolved yield distribution measurements show that BSV-driven atomic ionization is statistically structured. Intensity conditioning reveals the coherent-field-like response of ionization of atoms with BSV, whereas $\mathcal{M}_2(E)$ and $\mathcal{M}_2(\mathbf{p})$ reveal how photon-number fluctuations of the driving field are transferred into phase-space-resolved electron-yield fluctuations.

In conclusion, we have performed shot-resolved BSV–photoelectron coincidence measurements on strong-field ionization of atoms and reconstructed the energy- and momentum-resolved single-shot yield statistics. The results show that the BSV-driven response is conditionally coherent-field-like in its cutoff scaling, while its yield statistics retain the imprint of the broad photon-number fluctuations of the driving field: high-energy and high-momentum electrons preferentially sample rare high-intensity BSV shots. Beyond identifying this statistical transduction in an isolated atomic system, this work introduces the energy- and momentum- resolved yield statistics as experimentally accessible observables for strong-field quantum physics. Such observables may provide benchmarks for theories beyond the classical-field approximation and offer a route to single-shot resolved strong-field spectroscopy. Since the ionization process effectively probes the instantaneous field amplitude, photoelectron can serve as a sensitive detector of quantum fluctuations in intense optical fields. This has implication light-matter entanglement after above-threshold ionization of atoms \cite{2022ATIentanglementPhysRevA.106.063705,2024entanglementscireport,2025CiappinaPerspective} and dissociation of molecules \cite{2026longMolecule}.

This work is supported by the National Key R$\&$D Program (No. 2022YFA1604301), the Natural Science Foundation of China (Nos. 12334013) and the Fundamental and Interdisciplinary Disciplines breakthrough plan of the Ministry of Education of China (No. JYB2025XDXM201).

\bibliography{reference}

\end{document}